\documentclass[aps,pra,reprint,amsmath,amssymb,superscriptaddress,nofootinbib,floatfix]{revtex4-2}
\usepackage{bm,mathtools,microtype,graphicx,mathrsfs,hyperref}
\hypersetup{hidelinks}
\newcommand{\D}{\mathcal D}

\newcommand{\PT}{\mathsf T_2}

\begin{document}

\title{Coherence-Induced Entanglement in Ideal Dicke Superradiance}

\author{Stephan Hartmann}
\email{S.Hartmann@lmu.de}
\affiliation{Munich Center for Mathematical Philosophy, Ludwig-Maximilians-Universit\"at M\"unchen, 80539 Munich, Germany}

\begin{abstract}
Ideal collective (Dicke) decay preserves separability for separable
initial states that are diagonal in the symmetric Dicke basis,
including full inversion.  We show that the same dynamics generates
pairwise entanglement from every coherent product preparation
\(|\psi_p\rangle^{\otimes N}\), obtained from full inversion by a single
global pulse, for every finite \(N\ge2\) and every excitation
probability \(0<p<1\).  Every pair of emitters is entangled at all
sufficiently late finite times, because a two-quantum coherence decays
more slowly, by one unit of the collective rate, than the competing
excited populations.  The short-time onset is linear in time below the
equator of the Bloch sphere, quadratic at the equator, and preceded by
a nonzero separable interval above it; the threshold \(p=1/2\) is the
same for every \(N\).  A phase-randomized preparation with the same
Dicke populations, and hence the same emitted intensity, remains
separable.  The partial-transpose eigenvalue that witnesses the
entanglement is exactly proportional to the transverse spin variance
relative to its coherent-state value, so its negativity also certifies
transverse spin squeezing generated by the decay alone.  Numerical
results up to \(N=128\) show an approximately \(1/N\) decrease of the
peak pairwise negativity at and below the equator, together with
Wineland squeezing of about one decibel.  For two emitters we obtain
the exact separability boundary and concurrence; near full inversion we
derive fixed-\(N\) asymptotics of the witness-crossing time, which
bounds the onset from above.  We give a three-correlator Pauli witness
and assess additional decay and dephasing.
\end{abstract}

\maketitle

\section{Introduction}

Dicke superradiance is the paradigmatic example of cooperative
spontaneous emission \cite{Dicke1954,GrossHaroche1982}.  In the ideal
small-sample limit the atomic state obeys
\begin{equation}
 \partial_t\rho=\Gamma\D[J_-]\rho,\qquad
 J_-=\sum_{i=1}^N\sigma_-^{(i)},
 \label{eq:master}
\end{equation}
with \(\D[L]\rho=L\rho L^\dagger-\tfrac12\{L^\dagger L,\rho\}\).  We use
the dimensionless time \(\tau=\Gamma t\), and dots denote
\(d/d\tau\).  Whether the collective enhancement of the emitted
intensity is accompanied by atomic entanglement has recently been
settled for an important class of initial states.  For
permutation-symmetric states diagonal in the Dicke basis, separability
criteria were given by Wolfe and Yelin \cite{WolfeYelin2014} and
completed by Yu, who showed that such states are separable if and only
if their partial transpose is positive \cite{Yu2016}.  Ba{\ss}ler proved
that Eq.~\eqref{eq:master} preserves separability for every separable,
symmetric, Dicke-diagonal initial state, the fully inverted state
\(|e\rangle^{\otimes N}\) included \cite{Bassler2025}, and Rosario
\emph{et al.} showed, analytically for \(N=2\) and numerically up to
\(N=50\), that the state decaying from full inversion is a mixture of
coherent spin states \cite{RosarioEtAl2025}; a constructive proof of
this decomposition for every \(N\) was given recently
\cite{Bostan2026}.  The same conclusion is
reached from the emission side: the superradiant burst from full
inversion does not witness entanglement \cite{LohofEtAl2023}, and the
absence of entanglement in undriven Dicke decay has been taken as the
reason why spin squeezing by collective emission requires a drive
\cite{WolfeYelin2014squeezing}.

We ask what happens just outside the Dicke-diagonal class, under the
same decay generator.  The simplest preparation outside it is the
coherent product state
\begin{equation}
 |\Psi_p\rangle=|\psi_p\rangle^{\otimes N},\qquad
 |\psi_p\rangle=\sqrt p\,|e\rangle+e^{i\phi}\sqrt{1-p}\,|g\rangle,
 \label{eq:initial}
\end{equation}
obtained from full inversion by one resonant global pulse,
\(|\Psi_p\rangle=e^{-i\theta J_y}|e\rangle^{\otimes N}\) with
\(p=\cos^2(\theta/2)\) the excited-state probability of each emitter
(\(\langle\sigma_z\rangle=2p-1\), so \(p=1/2\) is the equator of the
Bloch sphere).  Equivalently, if the ensemble is prepared from its
ground state by a single pulse, full inversion requires a pulse area of
exactly \(\pi\), and a pulse-area error \(\epsilon\) lands inside the
family, at \(1-p=\sin^2(\epsilon/2)\).  We
idealize the pulse as short compared with the collective emission time:
it ends before the free decay begins, and the subsequent evolution is
generated by Eq.~\eqref{eq:master} alone.  The coherence therefore
enters only through the initial state.  This differs from coherently
driven collective emission, in which a drive acts throughout the
evolution.  The phase \(\phi\) is immaterial because
Eq.~\eqref{eq:master} is covariant under rotations about \(J_z\).  For
\(0<p<1\), \(|\Psi_p\rangle\) carries coherences between Dicke sectors,
which Eq.~\eqref{eq:master} never creates from Dicke-diagonal data.

We establish three results.  First, for every finite \(N\ge2\) and
every \(0<p<1\), every pair of emitters is entangled at all
sufficiently late finite times (Sec.~\ref{sec:eventual}).  Coherent
product preparation thus changes the entanglement behavior of undriven
collective decay at every finite ensemble size: separability
preservation under ideal collective decay depends on the initial state,
and it does not extend from the Dicke-diagonal class to tilted coherent
product preparations.  The physical reason is spectral: a two-quantum
coherence decays with slowest rate \(N-1\), whereas the excited
populations it competes with decay at rate \(N\), up to a polynomial
prefactor.  A control isolates the role of this coherence.  The
preparation with a uniformly random pulse phase has the same Dicke
populations as \(|\Psi_p\rangle\), hence the same emitted intensity and
the same photon-counting statistics, yet it stays separable
(Sec.~\ref{sec:control}).

Second, we classify the short-time onset from the full two-emitter
partial transpose: the onset is immediate and linear in time for
\(p<1/2\), immediate and quadratic at \(p=1/2\), and preceded by a
nonzero separable interval for \(p>1/2\).  The threshold is the same for
every \(N\) (Sec.~\ref{sec:short}).

Third, a distinguished partial-transpose eigenvalue is, along the whole
trajectory, half the transverse pair correlator
\(\langle\sigma_y\otimes\sigma_y\rangle\), and therefore exactly
proportional to the variance of the collective spin component normal to
the plane of the preparation rotation, relative to its coherent-state
value \cite{KitagawaUeda1993,WangSanders2003}.  Its negativity
certifies both pairwise entanglement and transverse spin squeezing.
For two emitters this criterion is necessary and sufficient throughout
the evolution; numerical checks support the same correspondence for
larger ensembles.  Numerical results up to \(N=128\) show an
approximately \(1/N\) decrease of the peak pairwise negativity at and
below the equator, accompanied by transverse squeezing that remains
appreciable over the sizes studied, about one decibel in Wineland's
parameter \cite{WinelandEtAl1994}; at late times Wineland squeezing is
proved for every finite \(N\) (Sec.~\ref{sec:magnitude}).

For \(N=2\) the complete separability boundary, the concurrence, and
the onset time are available in closed form (Sec.~\ref{sec:two}); they
serve as a benchmark.  Near full inversion we derive fixed-\(N\)
asymptotics of the time at which the witness first detects
entanglement, also in terms of the pulse-area error
(Sec.~\ref{sec:singular}).  Pairwise entanglement of every pair
excludes full separability of the \(N\)-atom state; we make no claim
about genuine multipartite entanglement.

These results extend the physical picture beyond the Dicke-diagonal
class; they do not contradict the theorems for that class
\cite{WolfeYelin2014,Yu2016,Bassler2025,RosarioEtAl2025}.  The exact
many-atom solutions of Eq.~\eqref{eq:master}
\cite{Lee1977I,Lee1977II,HolzingerEtAl2026,HolzingerGenes2025}, also
with incoherent pumping \cite{PoddarEtAl2025}, likewise take
Dicke-diagonal data, and recent work on emission from rotated
collective-spin states \cite{AlabbarZhangAgarwal2026} and on the
squeezing of the light emitted by tilted coherent spin states
\cite{ShahEtAl2026} does not address entanglement between the
emitters.  The two-atom master equation in the
Dicke limit was solved for arbitrary initial data by Jak\'obczyk
\cite{Jakobczyk2002,Jakobczyk2003Corrigendum}, whose analysis concerned
the asymptotic entanglement of products of two \emph{different}
single-atom states; that entanglement vanishes for identical
preparations.  Common-reservoir entanglement of spatially separated
atoms \cite{FicekTanas2002,FicekTanas2003,FicekTanas2008} relies on the
antisymmetric channel, which is absent here: the dynamics stays in the
symmetric sector.

Two further distinctions concern the object studied and the resources
used.  Zhang, Malz, and Rabl analyzed entanglement along quantum
trajectories of collective decay \cite{ZhangMalzRabl2025}, and
entanglement and spin squeezing conditioned on the photon record have
been studied for coherent spin states
\cite{RosarioCidrimBachelard2025,RosarioEtAl2026}; we consider the
unconditional pair density operator (Sec.~\ref{sec:discussion}).  For
the unconditional state, Ref.~\cite{RosarioEtAl2026} also reports
numerical evidence of spin squeezing from tilted coherent spin states
and notes that entanglement is then generated.  Both observations
agree with the present results, which establish them analytically for
every \(N\) (Secs.~\ref{sec:eventual} and \ref{sec:squeezing}).  Existing schemes for dissipative spin
squeezing of collective spins use a coherent drive acting throughout
the evolution
\cite{WolfeYelin2014squeezing,DallaTorreEtAl2013,GonzalezTudelaPorras2013}
or an engineered squeezed reservoir \cite{KoppenhoeferEtAl2023}; here
the only ingredients are a single preparation pulse and the undriven
collective decay.  Derivations are given in the Supplemental Material
(SM) \cite{SupplementalMaterial}.

\section{Model and two-body reduction}
\label{sec:model}

In the permutation-symmetric Dicke basis \(\{|k\rangle\}_{k=0}^N\)
(\(k\) excitations), Eq.~\eqref{eq:master} becomes the triangular
system
\begin{equation}
 \dot\rho_{m,n}
 =\sqrt{h_{m+1}h_{n+1}}\,\rho_{m+1,n+1}
 -\tfrac12(h_m+h_n)\rho_{m,n},
 \label{eq:triangular}
\end{equation}
with \(h_k=k(N-k+1)\).
It conserves the coherence order \(d=m-n\), so each chain
\(x^{(d)}_n=\rho_{n+d,n}\) evolves independently.  For
Eq.~\eqref{eq:initial} with \(\phi=0\), which we use from now on,
\(\rho_{m,n}(0)=c_mc_n\) with
\(c_k=\binom Nk^{1/2}p^{k/2}(1-p)^{(N-k)/2}\), and all matrix elements
stay real.

Permutation symmetry makes all two-emitter reductions \(R^{(2)}\)
identical.  We label its elements in the pair basis
\(\{|ee\rangle,|S\rangle,|gg\rangle\}\),
\(|S\rangle=(|eg\rangle+|ge\rangle)/\sqrt2\), on which \(R^{(2)}\) is
supported: \(R^{(2)}_{22}\), \(R^{(2)}_{11}\), and \(R^{(2)}_{00}\) are
the populations of \(|ee\rangle\), \(|S\rangle\), and \(|gg\rangle\)
(so \(\tfrac12R^{(2)}_{11}\) is the population of \(|eg\rangle\)), and
\(R^{(2)}_{20}=\langle ee|R^{(2)}|gg\rangle\) is the two-quantum
coherence.  The last two govern entanglement.  Counting two-atom
configurations gives (SM, Sec.~I)
\begin{equation}
 \begin{gathered}
 \tfrac12R^{(2)}_{11}=\sum_{k=1}^{N-1}\frac{k(N-k)}{N(N-1)}\,\rho_{k,k},
 \\
 R^{(2)}_{20}=\sum_{r=0}^{N-2}
 \frac{\binom{N-2}{r}}{\sqrt{\binom N{r+2}\binom Nr}}\,\rho_{r+2,r}.
 \end{gathered}
 \label{eq:R11R20}
\end{equation}
The singlet \(|A\rangle=(|eg\rangle-|ge\rangle)/\sqrt2\) is an exact
eigenvector of the partial transpose \((R^{(2)})^{\PT}\), so that
\begin{equation}
 (R^{(2)})^{\PT}=\mathsf B\oplus\mu_N,
 \qquad
 \mu_N(\tau)=\tfrac12R^{(2)}_{11}(\tau)-R^{(2)}_{20}(\tau),
 \label{eq:mu}
\end{equation}
with a \(3\times3\) block \(\mathsf B\) on
\(\{|ee\rangle,|S\rangle,|gg\rangle\}\) (SM, Sec.~II).  The singlet is
an eigenvector of the partially transposed pair state; it is not
populated in the physical state, which remains supported on the triplet
during ideal symmetric decay.  A negative \(\mu_N\) therefore signals
entanglement of a triplet-supported state, and \(\mu_N\) is the
expectation value of the witness obtained by partially transposing the
singlet projector (Sec.~\ref{sec:detection}).  We call \(\mu_N\) the
witness eigenvalue.

The pair is entangled when \((R^{(2)})^{\PT}\) has a negative eigenvalue
(NPT) \cite{Peres1996,HorodeckiEtAl1996}.  Thus \(\mu_N<0\) is
sufficient for pairwise entanglement for every \(N\).  It is also
necessary when \(\mathsf B\ge0\); this we prove along the whole
trajectory only for \(N=2\), and for \(N>2\) we support it numerically
(Sec.~\ref{sec:singular}).  We define the onset time and the witness crossing time
\begin{equation}
 \begin{aligned}
 \tau_{\rm ent}&=\inf\{\tau>0:\lambda_{\min}[(R^{(2)})^{\PT}(\tau)]<0\},\\
 \tau_W&=\inf\{\tau>0:\mu_N(\tau)<0\},
 \end{aligned}
 \label{eq:onset-def}
\end{equation}
so that \(\tau_{\rm ent}\le\tau_W\) exactly, with equality whenever
\(\mathsf B\) stays positive up to \(\tau_W\).  At \(\tau=0\) the
reduced state is the pure product
\(|\psi_p\psi_p\rangle\langle\psi_p\psi_p|\); its partial transpose has
one unit eigenvalue and a three-dimensional kernel, which is what makes
the short-time problem nontrivial.  As a measure we use the normalized
two-qubit negativity
\(\mathcal N=2\max(0,-\lambda_{\min}[(R^{(2)})^{\PT}])=\|(R^{(2)})^{\PT}\|_1-1\),
which is twice the trace-norm negativity
\((\|\rho^{\PT}\|_1-1)/2\) used in part of the literature; with this
normalization \(\mathcal N\) coincides with the concurrence for the
two-emitter family of Sec.~\ref{sec:two}.

\section{Exact two-emitter phase diagram}
\label{sec:two}

\begin{figure}[t]
 \centering
 \includegraphics[width=\columnwidth]{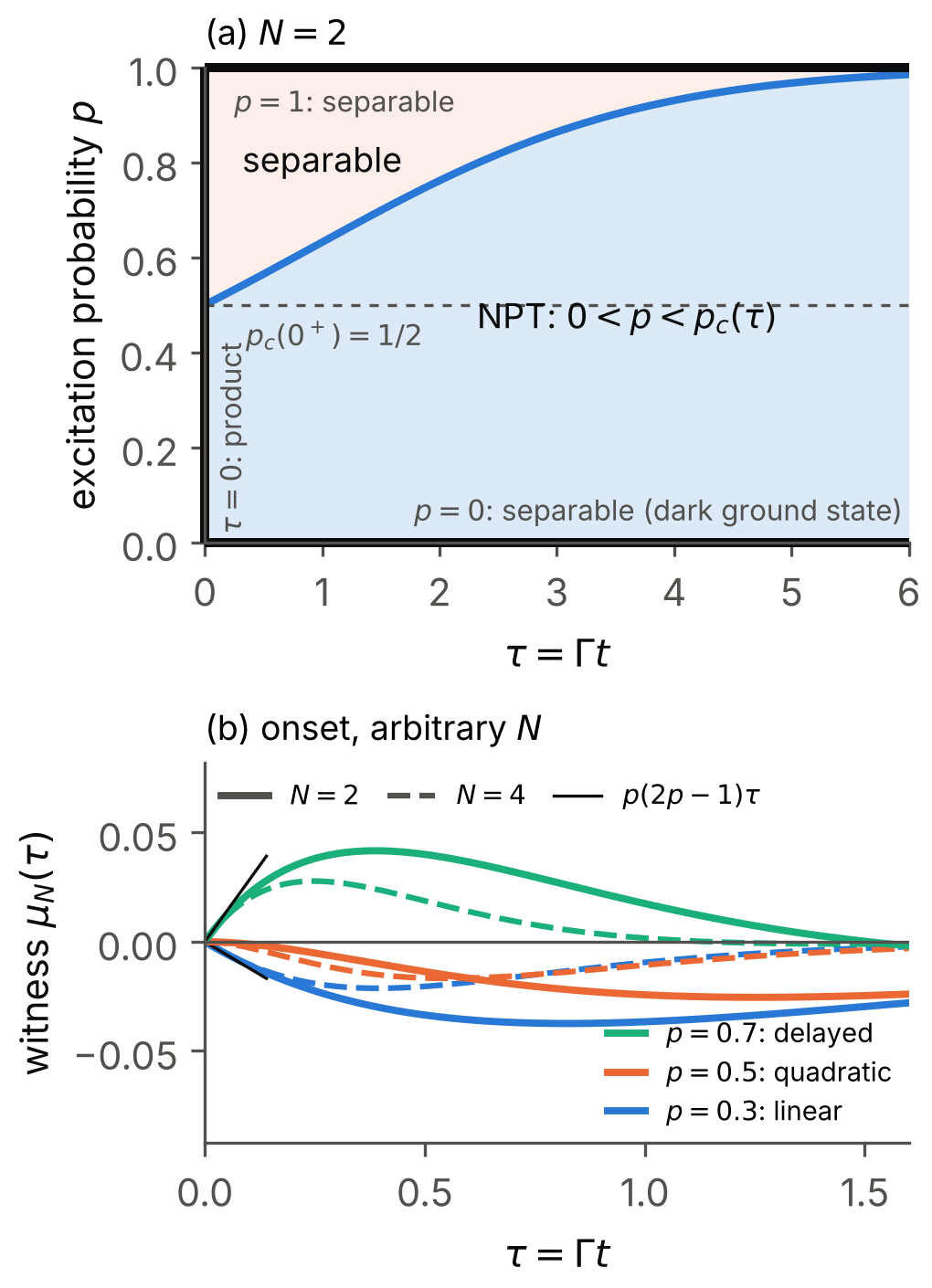}
 \caption{(a) Exact phase diagram for \(N=2\) emitters, collective
 decay from \(|\psi_p\rangle^{\otimes2}\), Eq.~\eqref{eq:pc}, as a
 function of \(\tau=\Gamma t\).  The curve \(p_c(\tau)\) separates the
 NPT region (blue, below) from the separable region (orange, above).
 Thick black lines mark separable states: the product line \(\tau=0\)
 and the endpoints \(p=0\) (stationary dark ground state) and \(p=1\)
 (full inversion).  For \(p\le1/2\) every \(\tau>0\) is NPT.  The curve
 is the closed form; no time evolution is involved.  (b) The three
 onset types of Eq.~\eqref{eq:regimes}, which hold for every finite
 \(N\): witness eigenvalue \(\mu_N(\tau)\) for \(p=0.3\) (linear),
 \(p=0.5\) (quadratic), and \(p=0.7\) (delayed), for \(N=2\) (solid) and
 \(N=4\) (dashed).  Thin black lines: the \(N\)-independent initial
 tangents \(p(2p-1)\tau\) of Eq.~\eqref{eq:mu-expansions}.}
 \label{fig:phase}
\end{figure}

For \(N=2\), Eq.~\eqref{eq:triangular} is solved in closed form (SM,
Sec.~II), and
\begin{equation}
 \begin{gathered}
 \lambda_A(p,\tau)\equiv\mu_2
 =pe^{-\tau}\left(1-e^{-\tau}+\tau e^{-\tau}\right)
 \bigl[p-p_c(\tau)\bigr],
 \\
 p_c(\tau)=\frac{e^\tau-1}{e^\tau-1+\tau}.
 \end{gathered}
 \label{eq:lambdaA}
\end{equation}
The prefactor is positive for \(p,\tau>0\).  The block \(\mathsf B\) is
positive definite for all \(0<p<1\), \(\tau>0\), as follows from
Sylvester's criterion with a Bernstein representation of its determinant
(SM, Sec.~III).  Since a positive partial transpose is necessary and
sufficient for two-qubit separability \cite{Peres1996,HorodeckiEtAl1996},
\begin{equation}
 \rho_2(p,\tau)\ \text{is entangled}
 \iff 0<p<p_c(\tau).
 \label{eq:pc}
\end{equation}
The boundary rises monotonically from
\(p_c=\tfrac12+\tfrac\tau8+O(\tau^2)\) to
\(p_c=1-\tau e^{-\tau}+O(\tau^2e^{-2\tau})\) (Fig.~\ref{fig:phase}).
Every \(0<p<1\) is eventually crossed, the endpoint \(p=1\) never: at
\(p=1\) there is no \(|ee\rangle\)--\(|gg\rangle\) coherence to begin
with, so \(\lambda_A=\tfrac12R^{(2)}_{11}\ge0\), whereas for every
\(p<1\) the coherence, of initial size \(p(1-p)\), outlives the
population.  Because \(p_c\) is monotone, a two-emitter state that has
become entangled remains entangled: for \(N=2\) the absence of a
return to separability is exact.  For \(1/2<p<1\) the onset time solves
\(e^{\tau}=1+\tfrac p{1-p}\tau\),
\begin{equation}
 \tau_{\rm ent}(p)=-W_{-1}\!\left[-\tfrac{1-p}{p}e^{-(1-p)/p}\right]
 -\tfrac{1-p}{p},
 \label{eq:n2-lambert}
\end{equation}
with \(W_{-1}\) the lower branch of the Lambert function.  For this
two-emitter family the negative eigenvector is the singlet, and the
Wootters concurrence \cite{Wootters1998} equals the normalized
negativity, \(C=\mathcal N=2\max(0,-\lambda_A)\) (SM, Sec.~VII;
Ref.~\cite{VerstraeteEtAl2001}).  This equality is a property of the
family, not a general two-qubit identity.

This solution agrees with the general two-atom Dicke-limit solution of
Ref.~\cite{Jakobczyk2003Corrigendum} (with \(\gamma_0t\leftrightarrow\tau\)).
The asymptotic state there is entangled only when the two atoms are
prepared differently, through a surviving antisymmetric component; for
\(\Psi=\Phi=\psi_p\) that component is absent, and the entanglement of
Eq.~\eqref{eq:pc} is entirely transient.  It also differs from the
delayed sudden birth of entanglement of two spatially separated
excited atoms \cite{FicekTanas2008}, which is driven by slow population
of \(|A\rangle\); in the ideal Dicke limit \(|A\rangle\) is never
populated.

\section{Arbitrary \texorpdfstring{$N$}{N}: onset and eventual entanglement}
\label{sec:arbitraryN}

\subsection{Short-time spectrum}
\label{sec:short}

Write \(M(\tau)=(R^{(2)})^{\PT}(\tau)=M_0+\tau M_1+\tfrac12\tau^2M_2+\dots\)
and let \(|\chi_p\rangle=\sqrt{1-p}\,|e\rangle-\sqrt p\,|g\rangle\), so that
\(\{|\chi_p\chi_p\rangle,|S_p\rangle,|A\rangle\}\), with
\(|S_p\rangle=(|\psi_p\chi_p\rangle+|\chi_p\psi_p\rangle)/\sqrt2\), is an
orthonormal basis of \(\ker M_0\).

\emph{Proposition 1 (SM, Secs.~IV--V).}  For every finite \(N\ge2\) and
\(0<p<1\): (a) \(\mu_N'(0)=p(2p-1)\) and
\(\mu_N''(0)|_{p=1/2}=-(N-1)/4\); (b) the first-order motion of the
kernel is
\begin{equation}
 P_0M_1P_0=p\,|S_p\rangle\langle S_p|+p(2p-1)\,|A\rangle\langle A|,
 \label{eq:kernel}
\end{equation}
so that \(|v\rangle=|\chi_p\chi_p\rangle\) is flat at first order; and
(c) the eigenvalue issuing from \(|v\rangle\) is
\begin{equation}
 \lambda_{\rm flat}(\tau)=p^2(2p^2-2p+1)\,\tau^2+O(\tau^3)>0 .
 \label{eq:flat}
\end{equation}

Part (c) is essential.  For \(p>1/2\) the first-order kernel spectrum
is \(\{0,p,p(2p-1)\}\), and its two positive entries alone do not
establish an initial separable interval: the zero first-order
eigenvalue prevents the linear analysis from deciding the sign of that
branch, so its second-order motion must also be determined.
Equation~\eqref{eq:flat} closes this gap.

The first-order kernel spectrum, Eq.~\eqref{eq:kernel}, and the
quadratic coefficient of the flat symmetric branch,
Eq.~\eqref{eq:flat}, are independent of \(N\): in both calculations the
contributions of the \(N-2\) spectator atoms cancel exactly.  For the
flat branch the reason is elementary:
\(\langle\psi_p\psi_p|X|\chi_p\chi_p\rangle\ne0\) requires \(X\) to act
on both selected atoms, so each side of \(|v\rangle\langle v|\) in
\((\D^\dagger[J_-])^2|v\rangle\langle v|\) needs two ladder operators on
the pair; there are only four in total, so no term involving a
spectator survives (SM, Sec.~V, with an explicit symbolic check).  The
critical witness curvature \(\mu_N''(0)|_{p=1/2}=-(N-1)/4\), by
contrast, depends on \(N\); only its sign is \(N\) independent.  The
witness expansions are
\begin{equation}
 \mu_N(\tau)=
 \begin{cases}
 p(2p-1)\,\tau+O(\tau^2), & p\neq\tfrac12,\\[2pt]
 -\tfrac{N-1}{8}\,\tau^2+O(\tau^3), & p=\tfrac12.
 \end{cases}
 \label{eq:mu-expansions}
\end{equation}
At the equator the antisymmetric branch of Eq.~\eqref{eq:kernel} is also
flat at first order.  This additional degeneracy occurs in the
antisymmetric block \(\mu_N\), which is exactly decoupled from the
symmetric block \(\mathsf B\) containing the flat branch (c), so the
perturbative argument for Eq.~\eqref{eq:flat} applies unchanged
(SM, Sec.~V).  Because \(M(\tau)\) is real-analytic, the leading
coefficients fix the signs of all eigenvalue branches on a nonzero
interval, and Proposition~1 gives the onset classification
\begin{equation}
 \begin{array}{ccl}
 0<p<1/2 &:& \text{NPT immediately, at linear order};\\
 p=1/2 &:& \text{NPT immediately, at quadratic order};\\
 1/2<p<1 &:& \text{PPT on a nonzero initial interval}.
 \end{array}
 \label{eq:regimes}
\end{equation}
The onset threshold \(p=1/2\) is therefore the same for every finite
\(N\); the coefficients of the onset are not.  In Bloch variables
\(z=2p-1\), \(\mu_N'(0)=\tfrac12z(1+z)\): the first-order competition
reverses exactly at the equator [Fig.~\ref{fig:phase}(b)].

\subsection{Eventual entanglement}
\label{sec:eventual}

The two terms of \(\mu_N\) live in different coherence-order sectors.
The \(d=2\) chain \(x_r=\rho_{r+2,r}\) obeys
\(\dot x_r=\sqrt{h_{r+3}h_{r+1}}\,x_{r+1}-\lambda_rx_r\) with
\(\lambda_r=N-1+r(N-r-1)\), so its slowest rate is \(\lambda_0=N-1\).
All \(x_r(0)\) are positive, and positivity is preserved by
variation of constants.  Retaining only the \(r=0\) term of
Eq.~\eqref{eq:R11R20},
\begin{equation}
 R^{(2)}_{20}(\tau)\ge p(1-p)^{N-1}e^{-(N-1)\tau}.
 \label{eq:R20bound}
\end{equation}
The populations obey \(\dot\rho_{k,k}=h_{k+1}\rho_{k+1,k+1}-h_k\rho_{k,k}\)
with \(h_k\ge N\) for \(1\le k\le N\), equality holding only at \(k=1\) and
\(k=N\).  This rate degeneracy, emphasized in Ref.~\cite{HolzingerEtAl2026},
produces a polynomial prefactor, and repeated variation of constants
gives a polynomial \(P_N\) with
\begin{equation}
 \tfrac12R^{(2)}_{11}(\tau)\le P_N(\tau)e^{-N\tau}.
 \label{eq:R11bound}
\end{equation}
Hence
\(\mu_N\le e^{-(N-1)\tau}[P_N(\tau)e^{-\tau}-p(1-p)^{N-1}]\), and the
bracket is negative for all large \(\tau\).

\emph{Theorem.} For every finite \(N\ge2\) and every \(0<p<1\), the
two-emitter reduced state of ideal Dicke decay from
\(|\psi_p\rangle^{\otimes N}\) is NPT at all sufficiently late finite
times.

\begin{figure}[t]
 \centering
 \includegraphics[width=\columnwidth]{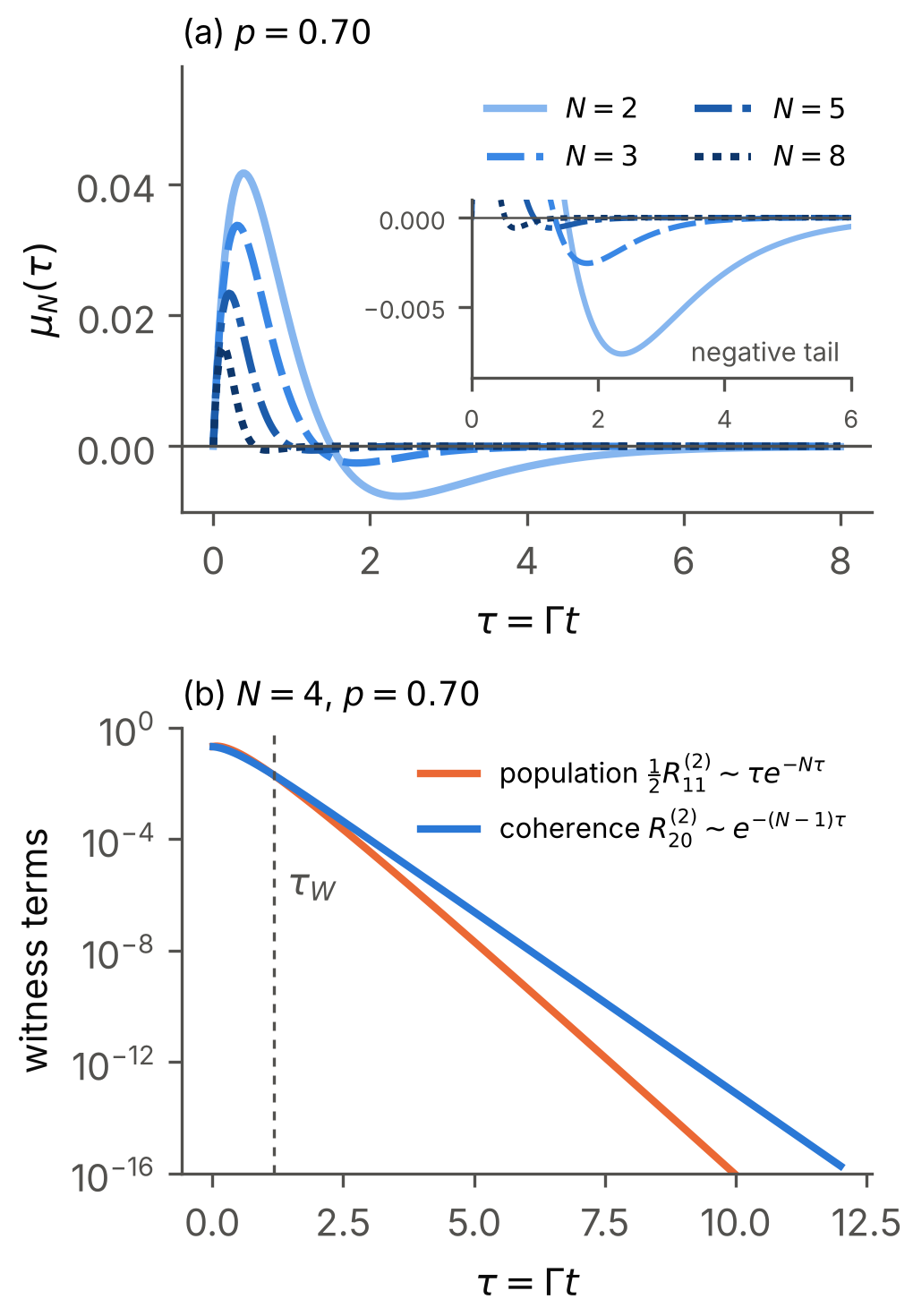}
 \caption{Mechanism of the delayed onset (\(p=0.70\)).  (a) Witness
 \(\mu_N(\tau)\) for several \(N\) (line styles distinguish \(N\)); the
 inset enlarges the negative tail, whose magnitude is small.  (b) The
 two competing terms of \(\mu_N\) for \(N=4\) on a logarithmic scale:
 the population \(\tfrac12R^{(2)}_{11}\sim\tau e^{-N\tau}\) and the
 two-quantum coherence \(R^{(2)}_{20}\sim e^{-(N-1)\tau}\) cross at the
 witness zero \(\tau_W\).  All curves are numerical evaluations, in
 60-digit arithmetic, of the exact poly-exponential solution of the
 finite system Eq.~\eqref{eq:triangular}.}
 \label{fig:mechanism}
\end{figure}

The theorem applies to every pair, so the \(N\)-atom state is not fully
separable at those times (genuine multipartite entanglement is not
addressed).  The entanglement tends to zero as the product ground state
is approached, and the theorem by itself does not exclude an
intermediate return to separability for \(N>2\), which we examine in
Sec.~\ref{sec:singular}.  The mechanism is a one-unit spectral
advantage,
\begin{equation}
 \Delta_{\rm coh}=N-1<N=\Delta_{\rm pop},
 \label{eq:gap}
\end{equation}
of the coherence that enters the PPT condition over the population it
competes with: the two-quantum coherence entering the witness decays
more slowly than the excited-population contribution against which it
competes (Fig.~\ref{fig:mechanism}).  In physical units the
advantage is \(\Gamma\) for every \(N\); relative to the rates
themselves it is \(1/N\).  The theorem establishes occurrence at every
finite \(N\), not a lower bound on the entanglement that is uniform in
\(N\).

\subsection{Role of the preparation coherence: a population-matched control}
\label{sec:control}

That the entanglement is carried by the preparation coherence, and not
by the populations, is made explicit by a control with the same
populations.  Let the phase \(\phi\) of Eq.~\eqref{eq:initial} be
common to all emitters but uniformly random from shot to shot,
\begin{equation}
 \begin{aligned}
 \bar\rho_p(0)&=\frac1{2\pi}\int_0^{2\pi}\!d\phi\,
 \bigl(|\psi_{p,\phi}\rangle\langle\psi_{p,\phi}|\bigr)^{\otimes N}\\
 &=\sum_{k=0}^N\binom Nk p^k(1-p)^{N-k}\,|k\rangle\langle k| .
 \end{aligned}
 \label{eq:control}
\end{equation}
This state is separable by construction and diagonal in the symmetric
Dicke basis, with the Dicke populations \(c_k^2\) of the phase-coherent
preparation.  Because Eq.~\eqref{eq:triangular} evolves each coherence
order independently, the populations \(\rho_{k,k}(\tau)\) of the two
preparations coincide at all times, and with them the mean emitted
intensity,
\begin{equation}
 I(\tau)=\Gamma\langle J_+J_-\rangle
 =\Gamma\sum_{k=1}^Nh_k\,\rho_{k,k}(\tau).
 \label{eq:intensity}
\end{equation}
The same is true of every photon-counting statistic of the collective
mode: the emission events \(\rho\mapsto J_-\rho J_+\) and the evolution
between them both conserve coherence order, so counting records depend
on the \(d=0\) chain only.  Yet the phase-coherent preparation develops
pairwise entanglement, whereas \(\bar\rho_p\) remains separable at all
times by the theorem of Ref.~\cite{Bassler2025}; in the pair state its
two-quantum coherence vanishes, and \(\mu_N=\tfrac12R^{(2)}_{11}\ge0\).
The mean superradiant emission trace therefore cannot distinguish the
two entanglement behaviors.  They differ only in phase-sensitive
quantities, such as the transverse variance of
Sec.~\ref{sec:squeezing}.  Partial phase noise interpolates between the
two cases (Sec.~\ref{sec:imperfections}).

\section{Delayed onset near full inversion}
\label{sec:singular}

At \(p=1\) no \(d=2\) coherence exists and none is created, so the
trajectory stays Dicke diagonal and separable.  For \(q=1-p\to0^+\) the
witness crossing moves to large times.  Because every chain is a finite sum of
exponentials with polynomial prefactors and coefficients polynomial in
\(p\), the late-time structure of the witness is explicit (SM,
Sec.~VI):
\begin{equation}
 e^{(N-1)\tau}\mu_N
 =a(p)\,\tau e^{-\tau}+b(p)\,e^{-\tau}-A_N(p)+r_N(p,\tau),
 \label{eq:late}
\end{equation}
with \(a(p)=p^N(N-1)^2\), the slow-mode amplitude
\(A_N(p)=\tfrac pq[1-p^N-Np^{N-1}q]=\binom N2q+O(q^2)\), and
\(|r_N|\le K_N(q\,\tau^{m}e^{-\tau}+\tau^{m}e^{-2\tau})\) for
\(p\in[\tfrac12,1]\) and \(\tau\ge1\), where \(K_N\) and \(m\) depend on \(N\) only.  The
first two terms come from the populations, the rate degeneracy
\(h_1=h_N=N\) producing the factor \(\tau\); \(A_N\) collects all feeding
of the slowest \(d=2\) mode.

\emph{Proposition 2 (SM, Sec.~VI).}  For every fixed \(N\ge2\) there is
\(q_0>0\) such that for \(0<q<q_0\) the witness \(\mu_N\) has exactly one
zero on \((0,\infty)\), at which it changes sign from positive to
negative and after which it stays negative, and the witness crossing
time obeys
\begin{align}
 \tau_W&=-W_{-1}\!\left[-\frac{Nq}{2(N-1)}\right]
 +O\!\left(\frac1{\log(1/q)}\right)
 \label{eq:lambertN}\\
 &=\log\frac1q+\log\log\frac1q+\log\frac{2(N-1)}N+o(1).
 \label{eq:tstar}
\end{align}
The proof uses Eq.~\eqref{eq:late} with uniform constants.
Positivity on \((0,\delta]\) follows from \(\mu_N'(0)=p(2p-1)\ge\tfrac14\).
On \([\delta,T]\) it follows from uniform convergence to the \(p=1\)
trajectory, on which \(\mu_N=\tfrac12R^{(2)}_{11}>0\).  On
\([T,2\log\frac1q]\) the function \(e^{(N-1)\tau}\mu_N\) is strictly
decreasing and changes sign once, and beyond \(2\log\frac1q\) it is
negative, because all its positive terms are \(o(q)\) there while
\(A_N\propto q\).  For \(N=2\), Eq.~\eqref{eq:lambertN} agrees with
Eq.~\eqref{eq:n2-lambert} up to \(O(q)\).

Equations~\eqref{eq:lambertN} and~\eqref{eq:tstar} are asymptotics of the
witness crossing.  Since \(\tau_{\rm ent}\le\tau_W\), they bound the true
onset from above; for \(N=2\) the two coincide exactly.  For \(N>2\),
that they coincide is a numerical finding, but a systematic one.  For
\(N=2,3,4,6,8,12,16\) and
\(p\in\{0.3,0.5,0.55,0.6,0.7,0.8,0.9,0.95,0.99,0.999\}\) we evaluated
\(\mathsf B\) in 60-digit arithmetic on 260 times in
\([10^{-3},40]\).  In every case the congruence-rescaled block
\(D\mathsf BD\), \(D=\mathrm{diag}(\mathsf B_{ii}^{-1/2})\), which has the
same inertia as \(\mathsf B\), is positive definite at every grid time.
Its smallest eigenvalue, \(\approx2\times10^{-7}\), occurs at the
earliest time, where the flat branch grows as \(\tau^2\),
Eq.~\eqref{eq:flat}.  In every case \(\mu_N\) changes sign exactly once
for \(p>1/2\) and never for \(p\le1/2\).  On these grids, therefore,
\(\tau_{\rm ent}=\tau_W\), and no return to separability occurs after
the onset; neither statement is proved for general \(N\) and all
parameters.

\begin{figure}[t]
 \centering
 \includegraphics[width=\columnwidth]{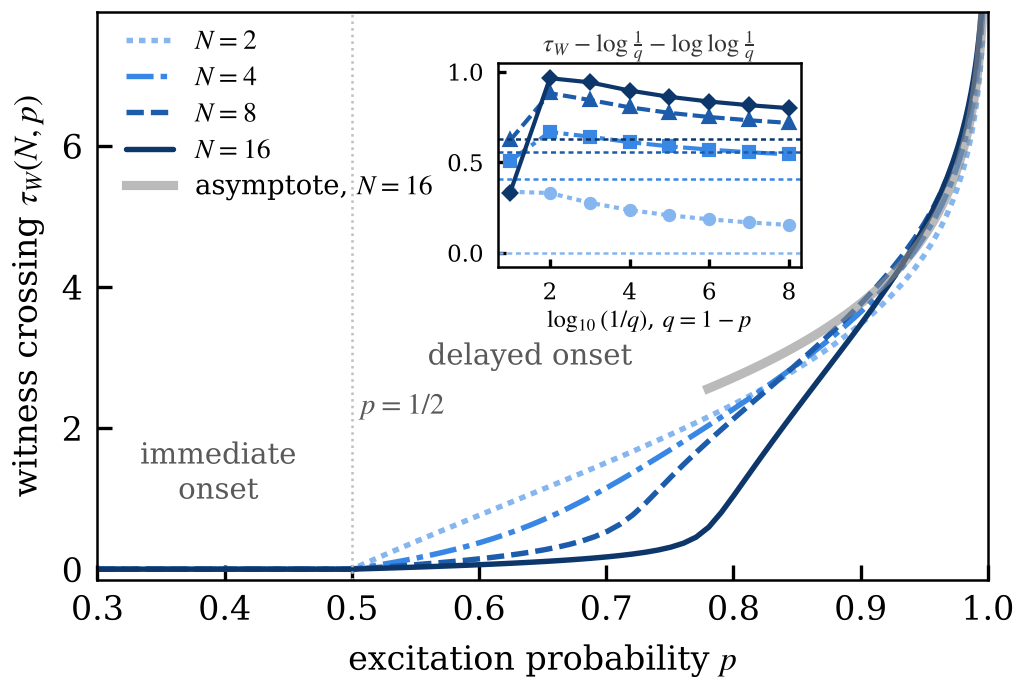}
 \caption{Witness crossing time \(\tau_W(N,p)\), Eq.~\eqref{eq:onset-def},
 which bounds the onset \(\tau_{\rm ent}\) from above; the two coincide
 for \(N=2\) and, for \(N>2\), on the audited grid of
 Sec.~\ref{sec:singular}.  Line styles distinguish \(N\).  The root
 \(\tau_W\) of the computed exact poly-exponential solution, evaluated
 with 50 significant digits, is located by bisection to \(10^{-12}\);
 this precision is required because near \(p=1\) the witness at its zero
 is of order \(e^{-(N-1)\tau_W}\).  For \(N=2\) the curve agrees with
 Eq.~\eqref{eq:n2-lambert} to \(10^{-6}\).  Thick gray line:
 Eq.~\eqref{eq:tstar} for \(N=16\).  Inset:
 \(\tau_W-\log\frac1q-\log\log\frac1q\) for \(q=10^{-1},\dots,10^{-8}\)
 (80 digits), approaching the constants \(\log\frac{2(N-1)}N\) (thin
 dotted) only slowly.  The Lambert form Eq.~\eqref{eq:lambertN} is far
 more accurate; its residual at \(q=10^{-8}\) is below \(0.04\) for
 every \(N\) shown.}
 \label{fig:onset}
\end{figure}

A small deviation from full inversion therefore moves the witness
crossing, and on the audited grid also the onset, from infinity to a
finite but logarithmically large time.  The leading term is the time
the slow \(d=2\) mode, of amplitude \(\propto q\), needs to overtake a
population decaying one unit faster.  In preparation language, a pulse
of area \(\pi+\epsilon\) applied to the ground state gives
\(q=\sin^2(\epsilon/2)\simeq\epsilon^2/4\), and Eq.~\eqref{eq:tstar}
becomes
\begin{equation}
 \tau_W=2\log\frac1{|\epsilon|}+\log\log\frac1{|\epsilon|}
 +\log\frac{16(N-1)}N+o(1).
 \label{eq:pulse-area}
\end{equation}
Arbitrarily small coherent pulse-area errors thus place the ideal
preparation in the entangling family.  Close to full inversion,
however, the witness crossing recedes logarithmically with the inverse
error, and the entanglement becomes very small
(Sec.~\ref{sec:mag}).  Like Eq.~\eqref{eq:tstar},
Eq.~\eqref{eq:pulse-area} is a statement about the witness-crossing
time, not about the exact onset for arbitrary \(N\), and it converges
slowly: for \(N=4\) and \(\epsilon=10^{-2}\) the crossing is at
\(\tau_W=13.55\), against \(13.22\) from Eq.~\eqref{eq:pulse-area} and
\(13.61\) from the Lambert form Eq.~\eqref{eq:lambertN}.  At fixed \(N\) and for \(p\)
close to \(1\), \(\tau_W\) lies several single-emitter lifetimes after
the superradiant burst.  None of these asymptotics is uniform in \(N\).
For \(1/2<p\lesssim0.85\), \(\tau_W\) moves to markedly earlier times
as \(N\) grows.  Around \(p\approx0.9\)--\(0.95\) its \(N\) dependence
is weak and non-monotone, and very close to \(p=1\) it increases slowly
with \(N\), as the constant \(\log\frac{2(N-1)}N\) implies
(Fig.~\ref{fig:onset}).  The convergence in Eq.~\eqref{eq:tstar} is
slow: the residual decays as \(\log\log(1/q)/\log(1/q)\).

\section{Magnitude, spin squeezing, detection, and imperfections}
\label{sec:magnitude}

\subsection{Magnitude}
\label{sec:mag}

\begin{figure}[t]
 \centering
 \includegraphics[width=\columnwidth]{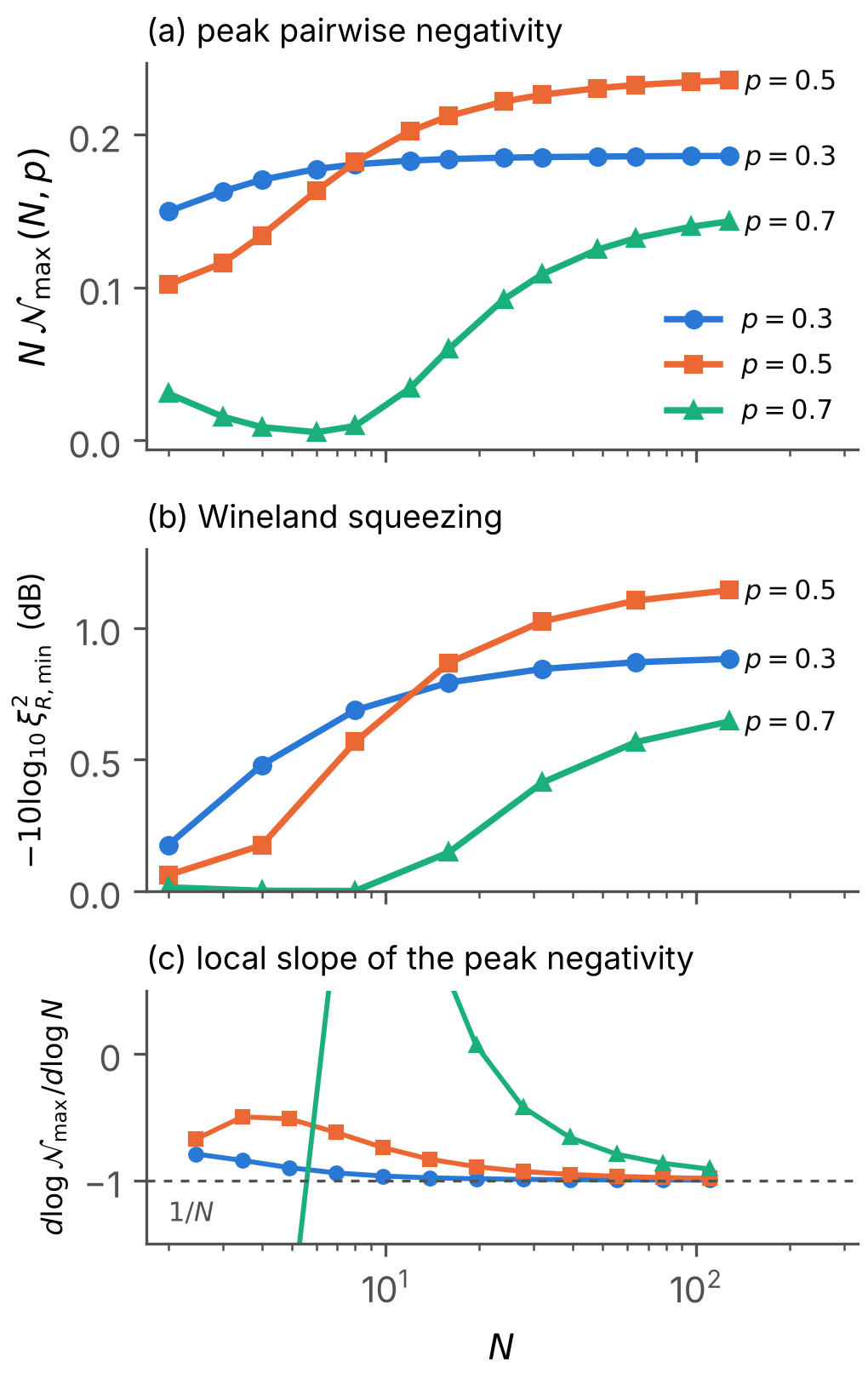}
 \caption{Size dependence of the pairwise entanglement and of the
 squeezing (finite-\(N\) data; no asymptotic law is implied).
 (a) \(N\mathcal N_{\max}\) versus \(N\), with the peak pairwise
 negativity
 \(\mathcal N_{\max}=\max_{\tau}2\max\{0,-\lambda_{\min}[(R^{(2)})^{\PT}]\}\);
 a \(1/N\) law corresponds to a flat curve.  By
 Eq.~\eqref{eq:xi-relation}, \(N\mathcal N_{\max}\) equals
 \(N(1-\xi_{y,\min}^2)/(N-1)\) whenever \(\mu_N\) is the smallest
 partial-transpose eigenvalue.  (b) Largest Wineland squeezing,
 \(-10\log_{10}\xi_{R,\min}^2\), Eq.~\eqref{eq:wineland} and
 Table~\ref{tab:squeezing}.  (c) Local slope
 \(d\log\mathcal N_{\max}/d\log N\) between consecutive \(N\).  For
 \(p=0.7\) the slope leaves the plotted range at small \(N\): the peak
 decreases up to \(N=6\) and increases beyond, as the onset moves into
 the superradiant burst (maximizing time \(1.04\) at \(N=6\), \(0.68\)
 at \(N=8\)), where the coherence that feeds the slow mode is still
 large.}
 \label{fig:scaling}
\end{figure}

For two emitters the global maximum of the concurrence (equal to the
normalized negativity) is \(C=0.0749\), at \(p\simeq0.304\),
\(\tau\simeq0.83\).  At fixed \(p\) the peak is \(0.051\) at \(p=1/2\)
and falls rapidly in the delayed regime: \(0.031\), \(0.015\),
\(1.1\times10^{-3}\), and \(2.4\times10^{-4}\) at \(p=0.6\), \(0.7\),
\(0.9\), and \(0.95\).  Every value is reproduced, to \(10^{-8}\), by
direct integration of the two-qubit master equation.  For larger
ensembles (Fig.~\ref{fig:scaling}), numerical results up to \(N=128\)
show an approximately \(1/N\) decay of the peak pairwise negativity for
\(p\le1/2\).  At \(p=0.3\), \(N\mathcal N_{\max}\) has levelled off at
\(0.186\); at \(p=1/2\) it is still slowly increasing (\(0.236\) at
\(N=128\)); in the delayed regime the approach is slower and
non-monotone.  This trend is consistent with the bound \(C\le2/N\) on
the pairwise concurrence of permutation-symmetric states
\cite{KoashiBuzekImoto2000}, which, however, does not by itself imply a
\(1/N\) law; we do not claim an asymptotic scaling law.  The theorem of
Sec.~\ref{sec:eventual} establishes finite-time occurrence for every
finite \(N\); it does not provide a nonzero lower bound uniform in \(N\)
or in the distance from full inversion.  A \(1/N\) decrease of each
pair correlator is, however, what a collective variance reduction of
order one implies when it is distributed over \(N(N-1)/2\) pairs;
Sec.~\ref{sec:squeezing} makes this precise.  The peak values are
computed in double precision on a geometric time grid with local
refinement.  The non-monotonic size dependence at \(p=0.7\) is a
genuine feature: it is unchanged on a four times denser and on a
uniform time grid, and the peak values and maximizing times are
archived \cite{ZenodoArchive}.

\subsection{Spin squeezing}
\label{sec:squeezing}

For a permutation-invariant state the same-axis pair correlators
\(c_\alpha=\langle\sigma_\alpha\otimes\sigma_\alpha\rangle\) are fixed
by collective second moments,
\(c_\alpha=(4\langle J_\alpha^2\rangle-N)/[N(N-1)]\) with
\(J_\alpha=\tfrac12\sum_i\sigma_\alpha^{(i)}\), and the singlet
eigenvalue of Eq.~\eqref{eq:mu} is
\begin{equation}
 \mu_N=\tfrac14\,(1-c_x+c_y-c_z)
 =\frac{N^2-4\langle\mathbf J^2\rangle+8\langle J_y^2\rangle}{4N(N-1)}
 \label{eq:W-collective-general}
\end{equation}
(SM, Sec.~VII).  Ideal decay from \(|\psi_p\rangle^{\otimes N}\) never
leaves the maximal-spin sector \(j=N/2\), where
\(\langle\mathbf J^2\rangle=N(N+2)/4\), equivalently
\(c_x+c_y+c_z=1\).  Along the whole trajectory, therefore,
\begin{equation}
 \mu_N=\tfrac12\,c_y=\frac{4\langle J_y^2\rangle-N}{2N(N-1)}
 =\frac{\xi_y^2-1}{2(N-1)},
 \qquad
 \xi_y^2\equiv\frac{4\langle J_y^2\rangle}{N}.
 \label{eq:W-collective}
\end{equation}
In the frame of the preparation phase \(\langle J_y\rangle=0\), so
\(\langle J_y^2\rangle\) is the variance of the collective spin
component normal to the plane of the preparation rotation, and the mean
spin lies in the \(x\)--\(z\) plane; this axis rotates with \(\phi\).
Equation~\eqref{eq:W-collective} says that the pair is NPT through the
singlet channel exactly when this variance falls below its
coherent-state value \(N/4\), which is also why \(\mu_N(0)=0\).  Since
\(\xi_y^2\) bounds the minimal transverse variance from above,
\(\xi_y^2<1\) is spin squeezing in the sense of Kitagawa and Ueda
\cite{KitagawaUeda1993}, and \(c_y<0\) is the criterion by which such
squeezing implies pairwise entanglement of symmetric states
\cite{UlamOrgikhKitagawa2001,WangSanders2003,KorbiczEtAl2005,TothEtAl2009}.  The
theorem of Sec.~\ref{sec:eventual} and the classification of
Sec.~\ref{sec:short} can therefore be restated: undriven ideal Dicke
decay squeezes the transverse spin of every tilted coherent spin state,
immediately for \(p\le1/2\) and after a delay for \(p>1/2\), and the
squeezing persists at all sufficiently late finite times.  Whenever
\(\mu_N\) is the smallest partial-transpose eigenvalue (always for
\(N=2\); on the audited grid of Sec.~\ref{sec:singular} for \(N>2\)),
the normalized negativity and the squeezing determine each other,
\begin{equation}
 \xi_y^2=1-(N-1)\,\mathcal N ,
 \label{eq:xi-relation}
\end{equation}
the analogue, with the negativity in place of the concurrence, of the
Wang--Sanders relation \(\xi^2=1-(N-1)C\) \cite{WangSanders2003}.
Two questions should be kept apart: how large the squeezing is at its
optimum, and what is guaranteed analytically at late times.

\emph{Magnitude at the optimum.}  Equation~\eqref{eq:xi-relation}
relates the approximately \(1/N\) decrease of the peak pairwise
negativity in Fig.~\ref{fig:scaling}(a) to a variance reduction of
order one: \(1-\xi^2_{y,\min}=(N-1)\mathcal N_{\max}\), which is
\(0.185\) at \(p=0.3\) and \(0.234\) at \(p=1/2\) for \(N=128\).
Table~\ref{tab:squeezing} lists the minimal values of \(\xi_y^2\) and
of the Wineland parameter \cite{WinelandEtAl1994}
\begin{equation}
 \xi_R^2\equiv\frac{N\langle J_y^2\rangle}{|\langle\mathbf J\rangle|^2}
 =\xi_y^2\,\frac{(N/2)^2}{|\langle\mathbf J\rangle|^2}\ \ge\ \xi_y^2 ,
 \label{eq:wineland}
\end{equation}
which measures the gain of a Ramsey measurement over the standard
quantum limit and penalizes the shortening of the mean spin during the
decay.  At \(N=128\) the Wineland parameter reaches
\(\xi_R^2=0.816\) (\(0.88\)~dB) at \(p=0.3\) and \(0.769\)
(\(1.14\)~dB) at \(p=1/2\), at a time \(\tau\approx1.4/N\) to \(2/N\)
inside the superradiant burst; the values are still increasing slowly
with \(N\) [Fig.~\ref{fig:scaling}(b)].  In the delayed regime the
squeezing is negligible for small \(N\) and grows once the onset has
moved into the burst (\(0.65\)~dB at \(p=0.7\), \(N=128\)).  These are
finite-\(N\) numbers.  They are consistent with a nonzero large-\(N\)
limit of the squeezing, but we do not claim one.  Independent numerical
evidence points the same way: for the unconditional state evolving
from tilted coherent spin states, Ref.~\cite{RosarioEtAl2026} reports,
for \(N\) up to \(600\), a maximal Kitagawa--Ueda squeezing that
saturates at about \(1.17\)~dB near the equator.  Their parameter is
minimized over the transverse directions and is thus bounded above by
\(\xi_y^2\); the present value at \(p=1/2\), \(N=128\) is
\(-10\log_{10}\xi_{y,\min}^2=1.16\)~dB (Table~\ref{tab:squeezing}).

\emph{Late times.}  The late-time statement is exact:

\emph{Corollary (SM, Sec.~VII).}  For every finite \(N\ge2\) and
\(0<p<1\), \(\xi_R^2<1\) at all sufficiently late finite times, and
\(\xi_R^2-1=2(N-1)\mu_N\,[1+o(1)]\).

The proof uses \(|\langle\mathbf J\rangle|\ge|\langle J_z\rangle|\ge
N/2-N\sum_{k\ge1}\rho_{k,k}\) and the population bound
\(\sum_{k\ge1}\rho_{k,k}\le\tilde P_N(\tau)e^{-N\tau}\), which follows
as Eq.~\eqref{eq:R11bound} does.  The mean-spin correction is therefore
\(O(\tau^me^{-N\tau})\), one unit faster than
\(\xi_y^2-1=2(N-1)\mu_N\le-2(N-1)p(1-p)^{N-1}e^{-(N-1)\tau}+O(\tau^me^{-N\tau})\):
the mean spin recovers its full length faster than the squeezing
advantage decays.  Wineland squeezing sets in later than the witness
crossing, since \(\xi_R^2\ge\xi_y^2\).  The corollary is an existence
statement.  The late-time squeezing is exponentially small and is not
by itself an attractive operating point; the useful signal is the
finite-time squeezing of Table~\ref{tab:squeezing}.  Its significance
is that it is generated by the decay alone, with neither a drive, nor
interactions, nor an engineered reservoir.

\begin{table}[t]
 \caption{Transverse squeezing generated by ideal Dicke decay from
 \(|\psi_p\rangle^{\otimes N}\): minimum over \(\tau\) of
 \(\xi_y^2=4\langle J_y^2\rangle/N\) and of the Wineland parameter
 \(\xi_R^2\) of Eq.~\eqref{eq:wineland}, with the Wineland value in dB
 and the time \(\tau_R\) at which it is reached.  Exact finite-\(N\)
 evolution of the \(d=0,1,2\) chains (double precision; script
 \texttt{verify\_spin\_squeezing.py}).  By Eq.~\eqref{eq:xi-relation},
 \(N(1-\xi_{y,\min}^2)/(N-1)\) reproduces \(N\mathcal N_{\max}\) of
 Fig.~\ref{fig:scaling} to \(10^{-4}\).}
 \label{tab:squeezing}
 \begin{ruledtabular}
 \begin{tabular}{cccccc}
 \(p\) & \(N\) & \(\xi_{y,\min}^2\) & \(\xi_{R,\min}^2\) & dB & \(\tau_R\)\\
 \hline
 0.3 & 2   & 0.925 & 0.960 & \(-0.18\) & 1.35\\
     & 8   & 0.842 & 0.854 & \(-0.69\) & 0.20\\
     & 32  & 0.820 & 0.823 & \(-0.85\) & 0.046\\
     & 128 & 0.815 & 0.816 & \(-0.88\) & 0.011\\
 0.5 & 2   & 0.949 & 0.986 & \(-0.06\) & 2.66\\
     & 8   & 0.841 & 0.877 & \(-0.57\) & 0.30\\
     & 32  & 0.781 & 0.790 & \(-1.03\) & 0.066\\
     & 128 & 0.766 & 0.769 & \(-1.14\) & 0.016\\
 0.7 & 2   & 0.985 & 0.997 & \(-0.02\) & 3.96\\
     & 8   & 0.992 & 1.000 & \(-0.001\) & 1.16\\
     & 32  & 0.895 & 0.909 & \(-0.41\) & 0.12\\
     & 128 & 0.858 & 0.862 & \(-0.65\) & 0.027
 \end{tabular}
 \end{ruledtabular}
\end{table}

\subsection{Detection}
\label{sec:detection}

Partially transposing the singlet projector gives the fixed observable
\begin{equation}
 W=\tfrac14\left(\openone\otimes\openone-\sigma_x\otimes\sigma_x
 +\sigma_y\otimes\sigma_y-\sigma_z\otimes\sigma_z\right),
 \label{eq:witness}
\end{equation}
with \(\langle W\rangle=\mu_N(\tau)\) for every \(N\), in the frame
fixed by the pulse phase \(\phi\) (SM, Sec.~VII).  It requires only the
three same-axis correlators \(c_\alpha\), not full two-qubit
tomography, and it is a valid witness for any two-qubit state.  With
\(M\) independent shots for each of the three settings (\(3M\) shots in
total) and ideal projective readout,
\begin{equation}
 \operatorname{Var}(\widehat W)=\frac1{16M}\sum_{\alpha}(1-c_\alpha^2)
 \le\frac3{16M}.
 \label{eq:var}
\end{equation}
Requiring \(|\langle W\rangle|\) to exceed three standard deviations
gives the indicative sampling estimate \(M\ge27/(16\langle W\rangle^2)\);
it is not a rigorous finite-sample confidence guarantee, and
preparation and readout errors are not included.  At the two-emitter
optimum, \(\langle W\rangle=-0.037\) and \(M\approx1.2\times10^3\) shots
per setting.  At \(p=0.95\), \(\langle W\rangle\approx-1.2\times10^{-4}\)
requires \(M\sim10^8\).  Deep in the delayed regime, detection is thus
demanding even under these idealized assumptions.

Equation~\eqref{eq:W-collective} offers two alternatives.  First, in
the maximal-spin sector the single correlator \(c_y\) suffices, and
\(c_y<0\) certifies pairwise entanglement for every state supported in
the symmetric subspace, where separable states are mixtures of
symmetric product states and have \(c_\alpha\ge0\)
\cite{WangSanders2003,TothGuhne2009}.  Second, \(\xi_y^2\) is accessible
from the distribution of outcomes of one collective measurement of
\(J_y\); the mean spin alone is insufficient.  For large \(N\) the
\(15\)--\(25\%\) reduction of the transverse variance in
Table~\ref{tab:squeezing} is the natural observable, and it is of the
size routinely resolved in spin-squeezing experiments
\cite{MaEtAl2011,PezzeEtAl2018}.  Three qualifications apply.
First, Eq.~\eqref{eq:W-collective} and the sufficiency of \(c_y<0\)
require support in \(j=N/2\), which permutation invariance alone does
not imply.  In general \(\langle W\rangle\) exceeds \(\tfrac12c_y\) by
\([N(N+2)-4\langle\mathbf J^2\rangle]/[4N(N-1)]\ge0\), which vanishes
only in the maximal-spin sector.  Individual decay populates lower
\(j\), and applying Eq.~\eqref{eq:W-collective} to such a state can
indicate entanglement that is absent; the three-correlator witness
Eq.~\eqref{eq:witness} does not have this limitation.  Second, the
sampling variance of a \(J_y^2\) estimator involves fourth moments and
readout noise and is not given by Eq.~\eqref{eq:var}.  Third, the
Wineland parameter requires the mean-spin length in addition, which the
same collective readout provides.

\subsection{Imperfections}
\label{sec:imperfections}

To quantify tolerances we add individual decay and collective
dephasing,
\begin{equation}
 \dot\rho=\D[J_-]\rho+\tfrac{\gamma}{\Gamma}\sum_i\D[\sigma_-^{(i)}]\rho
 +\tfrac{\kappa}{\Gamma}\D[J_z]\rho,
 \label{eq:imperfect}
\end{equation}
and compute the peak negativity for \(N=2\) (Table~\ref{tab:imperfect}).
Collective dephasing alone never entangles: it is an average over common
random rotations and maps every product preparation to a fully separable
mixture (SM, Sec.~X).  Individual decay alone is local and cannot entangle
either, but added to collective decay it populates the antisymmetric
state.  This produces entanglement even from full inversion (column
\(p=1\) of Table~\ref{tab:imperfect}; cf.\ Ref.~\cite{FicekTanas2008}).
Entanglement generated by local incoherent processes acting together
with superradiant decay has recently been analyzed in
Ref.~\cite{BurgessGauger2026}.  That entanglement is real, but it is
generated by the combined decay channels rather than by the
preparation coherence, so it is a background against which a signal
must be attributed.  Because peak
values at different \(p\) occur at different times, we also compare at a
common time, the time at which the coherent preparation reaches its
peak (SM, Sec.~VIII).  At that time the \(p=1\) control is still PPT
for \(p=0.3\) at every \(\gamma\le0.1\Gamma\) of
Table~\ref{tab:imperfect}, and for \(p=0.7\) at
\(\gamma\le0.03\Gamma\); within this model, the background channel
alone does not produce a signal then.  A PPT control excludes this
particular background explanation.  It does not by itself attribute a
signal uniquely to the preparation coherence in a general imperfect
experiment.

The population-matched preparation of Eq.~\eqref{eq:control} is a
sharper control, because it shares the Dicke populations of the signal
preparation; like the \(p=1\) control, it need not remain separable
once individual decay acts.  For \(N=2\) it is PPT at the signal time
in the same cases as the \(p=1\) control, and at \(p=0.3\) its own peak
negativity stays below \(3\times10^{-6}\) for \(\gamma\le0.1\Gamma\),
more than four orders of magnitude below the signal.  At \(p=0.9\), by
contrast, and at \(p=0.7\) for \(\gamma=0.1\Gamma\), it reproduces the
peak values of Table~\ref{tab:imperfect} to better than \(1\%\): those
entries are background, not coherence-induced entanglement (SM,
Sec.~VIII).

The immediate-onset regime is thus robust: at \(p=0.3\) the peak
negativity drops only from \(0.075\) to \(0.066\) for
\(\gamma=0.1\Gamma\).  The delayed regime is fragile.  The same pattern
holds for \(N=3\) and \(4\) in the full \(2^N\)-dimensional Hilbert
space (SM, Sec.~VIII): at \(p=0.3\) the peak drops by \(10\%\) for
\(\gamma=0.1\Gamma\), whereas at \(p=0.7\) it falls by three orders of
magnitude (\(N=3\)) or disappears (\(N=4\)) already for
\(\gamma=0.03\Gamma\), because the delayed coherence must survive for a
time \(\tau\gtrsim1.5\) during which individual decay acts on every
emitter.  How local decay and dephasing close the collective regime at
large \(N\) has recently been analyzed in
Ref.~\cite{BasslerLyneCuerda2026}.

\begin{table}[t]
 \caption{Peak negativity \(\mathcal N_{\max}\) for \(N=2\) under
 Eq.~\eqref{eq:imperfect}.  The column \(p=1\) gives entanglement
 generated by the combined decay channels, which provides a background
 control; ideal collective decay gives zero there.  The entries for
 \(p=0.9\) with \(\gamma>0\), and for \(p=0.7\) with
 \(\gamma=0.1\Gamma\), are reproduced by the population-matched control
 of Eq.~\eqref{eq:control} and are background.  Peaks in different columns occur at
 different times; a same-time comparison and the cases \(N=3,4\) are
 given in the SM.}
 \label{tab:imperfect}
 \begin{ruledtabular}
 \begin{tabular}{ccllll}
 \(\gamma/\Gamma\) & \(\kappa/\Gamma\) & \(p=0.3\) & \(p=0.7\) & \(p=0.9\) & \(p=1\)\\
 \hline
 0 & 0 & 0.0749 & 0.0153 & \(1.1\times10^{-3}\) & 0\\
 0.01 & 0 & 0.0739 & 0.0127 & \(6.8\times10^{-6}\) & \(1.0\times10^{-5}\)\\
 0.03 & 0 & 0.0719 & 0.0080 & \(4.7\times10^{-5}\) & \(7.2\times10^{-5}\)\\
 0.1 & 0 & 0.0657 & \(8.7\times10^{-5}\) & \(2.5\times10^{-4}\) & \(3.9\times10^{-4}\)\\
 0 & 0.01 & 0.0719 & 0.0135 & \(9.3\times10^{-4}\) & 0\\
 0 & 0.1 & 0.0470 & 0.0032 & \(9.4\times10^{-5}\) & 0\\
 0 & 0.3 & 0.0039 & \(2.4\times10^{-7}\) & \(9.5\times10^{-11}\) & 0
 \end{tabular}
 \end{ruledtabular}
\end{table}

Coherent imperfections act differently.  A common detuning
\(\Delta J_z\) is a product unitary in the rotating frame and leaves
every entanglement property exactly unchanged.  A collective Lamb shift
\(\Omega J_+J_-\), the form the cooperative dipole--dipole shift takes
in the permutation-symmetric small-sample limit, alters the onset
threshold: the immediate, linear onset extends to
\(p<p^*(\Omega)=s/(1+s)\) with \(s=\sqrt{1+4\Omega^2}\), so that even
the equatorial state entangles at linear order.  This threshold is
derived symbolically for \(N=2\) and checked numerically for
\(N\le6\); it is not proved for general \(N\) (SM, Sec.~VIII).  The
classification of Sec.~\ref{sec:short} is a statement about the
unshifted dissipator.

Finally, a shot-to-shot phase \(\phi\) shared by all emitters,
\(\int d\phi\,P(\phi)(|\psi_{p,\phi}\rangle\langle\psi_{p,\phi}|)^{\otimes N}\),
multiplies \(R^{(2)}_{20}\) by the second Fourier coefficient
\(\chi_2=\langle e^{-2i\phi}\rangle\), and eventual entanglement survives
whenever \(\chi_2\neq0\) (SM, Sec.~IX); the onset is delayed only
logarithmically in \(1/|\chi_2|\).  The uniform distribution of
Eq.~\eqref{eq:control} is the limit \(\chi_2=0\), in which no
entanglement is generated.  The independently averaged product
\([\int d\phi\,P(\phi)|\psi_{p,\phi}\rangle\langle\psi_{p,\phi}|]^{\otimes N}\)
is a different, genuinely mixed i.i.d.\ input that leaves the symmetric
sector; it is not treated here.

Two-emitter Dicke superradiance has been observed with superconducting
qubits coupled to a strongly damped resonator \cite{MlynekEtAl2014}.  On
such circuit-QED platforms global rotations and joint readout of the
correlators in Eq.~\eqref{eq:witness} are available, so a scan of
preparation angle and decay time could in principle map out
\(p_c(\tau)\).  For atomic ensembles in a cavity, where superradiant
pulses from coherently prepared states and collective spin readout are
both established, the transverse variance of Table~\ref{tab:squeezing}
is the natural target.  Within the noise model of
Eq.~\eqref{eq:imperfect}, Table~\ref{tab:imperfect} indicates that the
signal below and near the equator is robust to percent-level individual
decay and collective dephasing, whereas the delayed-regime examples are
substantially more sensitive to individual decay, with the tolerable
rate depending strongly on preparation and ensemble size.  Preparation fidelity, readout
errors, and larger ensembles with imperfections are not modeled, and
platform-specific feasibility requires a separate analysis.

\section{Discussion and conclusions}
\label{sec:discussion}

Table~\ref{tab:scope} summarizes what is established and how.

\begin{table}[t]
 \caption{Status of the results (finite \(N\), ideal model unless stated).}
 \label{tab:scope}
 \begin{ruledtabular}
 \begin{tabular}{p{0.60\columnwidth}p{0.32\columnwidth}}
 Result & Status\\
 \hline
 NPT at all sufficiently late finite times, \(0<p<1\) & proved, all \(N\)\\
 Immediate onset for \(p<1/2\) (linear) and \(p=1/2\) (quadratic) & proved, all \(N\)\\
 Nonzero initial PPT interval for \(1/2<p<1\) & proved, all \(N\)\\
 Separability boundary, concurrence, onset time, no return to separability (\(N=2\)) & proved, analytic\\
 \(\tau_{\rm ent}\le\tau_W\) & exact, all \(N\)\\
 Asymptotics of \(\tau_W\), single witness crossing near \(p=1\) & proved, fixed \(N\)\\
 Phase-averaged control, Eq.~\eqref{eq:control}: same populations, intensity, and counting statistics; separable & exact, all \(N\); separability by Ref.~\cite{Bassler2025}\\
 \(\tau_{\rm ent}=\tau_W\); no return to separability after onset (\(N>2\)) & numerical, \(N\le16\), audited grid\\
 \(\mu_N=\tfrac12c_y=(\xi_y^2-1)/[2(N-1)]\), Eq.~\eqref{eq:W-collective} & exact, \(j=N/2\) sector\\
 Wineland squeezing \(\xi_R^2<1\) at late times, \(0<p<1\) & proved, all \(N\)\\
 \(\mathcal N_{\max}\approx c(p)/N\) and \(1-\xi^2_{\min}\) of order one, for \(p\le1/2\) & numerical trend, \(N\le128\)\\
 Lamb-shift threshold \(p^*(\Omega)\) & \(N=2\) symbolic; \(N\le6\) numerical\\
 Same-time comparison with individual-decay background & numerical, \(N=2\); peaks \(N=3,4\)\\
 Exact delayed onset and complete phase diagram (\(N>2\)); no return to separability in general; large-\(N\) limit of the squeezing; mixed i.i.d.\ inputs; spatially resolved decay & open
 \end{tabular}
 \end{ruledtabular}
\end{table}

The results locate the boundary of the separability theorems for the
symmetric Dicke-diagonal class
\cite{WolfeYelin2014,Yu2016,Bassler2025,RosarioEtAl2025}.  Those
theorems hold within their class, and they do not extend beyond it:
the same generator entangles every pair as soon as a single global
rotation takes the initial state out of the class.  Separability
preservation under ideal collective decay thus depends on the initial
state; it does not extend from the Dicke-diagonal class to tilted
coherent-product preparations.  The population-matched control of
Sec.~\ref{sec:control} shows how little of this is visible in the
emitted intensity: two preparations with identical counting statistics
differ in whether the emitters become entangled.

In the language of spin squeezing the statement reads: undriven
collective emission does squeeze a coherent spin state.  The data up to
\(N=128\) suggest that the squeezing has a nonzero large-\(N\) limit
(see also Ref.~\cite{RosarioEtAl2026}), and the coherence-free endpoints \(p=0\) and \(p=1\) are the
preparations for which no squeezing can occur, because there is no
transverse coherence to squeeze.  This complements the driven and
reservoir-engineered schemes
\cite{WolfeYelin2014squeezing,DallaTorreEtAl2013,KoppenhoeferEtAl2023},
which reach far stronger squeezing at the price of continuous control;
here about one decibel of Wineland squeezing is produced by the
superradiant pulse itself.

The results are also consistent with the observation of Zhang, Malz,
and Rabl that factorized quantum trajectories reproduce local
observables of the burst in large ensembles \cite{ZhangMalzRabl2025}.
Their object is trajectory entanglement in an unraveling, ours the
unconditional two-emitter state.  The pairwise entanglement found here
is weak, but the pair correlators contribute collectively to a
measurable reduction of the transverse spin variance,
Eq.~\eqref{eq:W-collective}.  Negativity is not additive over
overlapping pairs, and whether this variance reduction affects burst
observables requires an argument of its own, which we do not attempt.
An older quantum-state-diffusion treatment reported spin-coherent
trajectories \cite{vanDorsselaerNienhuis1997}.  For the standard
state-diffusion equation, the drift at a coherent spin state has a
component of norm \(p(1-p)\sqrt{N(N-1)/2}\) normal to the
coherent-state manifold, so such trajectories can only be approximate
(SM, Sec.~XI).  This agrees with the theorem, which excludes any
product-state unraveling at times where \(\rho_2\) is NPT.  For full
inversion an exact diffusion of spin coherent states does exist, for
the phase-averaged \(P\) function \cite{Bostan2026}.  On the full
sphere, by contrast, the azimuthal diffusion coefficient of the
\(P\)-function equation of collective decay
\cite{NarducciCoulterBowden1974} is proportional to \(2p-1\) and
negative for \(p<1/2\) \cite{Bostan2026}, which is the regime of
immediate onset in Eq.~\eqref{eq:regimes}.  The same
\(p=1/2\) threshold also appears as a sign change in an \(SU(4)\)
Liouville-space description of collective decay \cite{Hartmann2016};
a note on this correspondence, which plays no role in the proofs, is
included in the computational archive \cite{ZenodoArchive}.

The fully inverted state is the coherence-free endpoint \(p=1\) of the
coherent-product family.  Ideal Dicke decay keeps it separable, while
every member with \(0<p<1\) develops pairwise entanglement at finite
time, with an \(N\)-independent onset transition at the equator.  The
difference is carried entirely by the two-quantum coherence that the
preparation pulse creates and that decays one unit of \(\Gamma\) more
slowly than the populations it competes with.  Arbitrarily small
coherent pulse-area errors in preparing full inversion from the ground
state place the ideal preparation in the entangling family, so within
this preparation scheme the separable trajectory from full inversion is
the exception rather than the rule.  Close to full inversion the effect
is of no practical size: the entanglement per pair vanishes as
\(p\to1\), and the witness crossing recedes as
\(2\log(1/|\epsilon|)\), Eq.~\eqref{eq:pulse-area}.  At and below the
equator, by contrast, it amounts to a transverse squeezing of about one
decibel in the sizes studied.  Three open questions are the exact onset
time in the delayed regime for \(N>2\), including a proof that the
witness detects the first crossing; the large-\(N\) limit of the
squeezing generated during the burst, which Fig.~\ref{fig:scaling} and
Table~\ref{tab:squeezing} suggest is nonzero; and the behavior of
general mixed i.i.d.\ inputs, which leave the symmetric sector.

\section*{Data Availability}
The Python scripts that generate all figures and tables and perform
the symbolic and numerical checks reported in this article and its
Supplemental Material, together with the resulting tables, are openly
available on Zenodo \cite{ZenodoArchive}.

\begin{acknowledgments}
Claude Fable 5 (Anthropic) was used as an assistive tool for literature searches, manuscript editing, code generation, and symbolic and numerical checks, including the preparation of plots. All AI-assisted code and calculations were independently checked, and all references and text were independently reviewed by the author, who takes full responsibility for the manuscript.
\end{acknowledgments}

\bibliography{references}
\end{document}